\documentclass{optica-article}

\journal{opticajournal} 

\articletype{Research Article}

\usepackage{lineno}

\begin{document}

\title{Modulation response of an integrated diode laser with narrowband intracavity feedback}

\author{A. Memon,\authormark{1, 2,*} P.J.M van der Slot,\authormark{1}, C. Rimoldi, \authormark{3, 4} M. Gioannini, \authormark{3} and K.-J. Boller \authormark{1}}

\address{
\authormark{1}Laser Physics and Nonlinear Optics,
Department for Science and Technology,
University of Twente, Enschede, the Netherlands\\

\authormark{2}Currently with Itility B.V.,
Eindhoven, the Netherlands\\

\authormark{3}DET - Department of Electronics
and Telecommunications,
Polytechnic University of Turin, Turin, Italy\\

\authormark{4}Currently with CNR-INO,
Istituto Nazionale di Ottica,
Sesto Fiorentino, FI, Italy
}

\email{\authormark{*}a.memon@utwente.nl} 


\begin{abstract*} 
We present the first experimental investigation of the intensity modulation (IM) response of a hybrid integrated extended cavity diode laser with narrowband frequency-selective feedback. The laser comprises of an InP-based semiconductor double-pass optical amplifier (SOA) and a silicon nitride waveguide circuit with two microring resonators forming a Vernier feedback mirror. Small signal modulation spectra are obtained by superimposing the DC diode pump current with a weak RF current in the frequency range of up to $5~\mathrm{GHz}$. Fine-tuning of the lasing frequency relative to the center frequency of the Vernier mirror is achieved through thermally induced changes of the laser cavity length using an integrated phase section. When tuning into the lower-frequency wing of the Vernier resonance, we observe suppression of the low-frequency response together with a frequency up-shift and enhancement of the modulation peak. The peak frequency increases from around $1.0~\mathrm{GHz}$ to $2.5~\mathrm{GHz}$ at $-2.2~\mathrm{GHz}$, while the maximum modulation enhancement increases from around $2$ to $16.5~\mathrm{dB}$. At larger detunings, the modulation peak becomes weaker and broader. To compare the measurements with theory, we numerically integrate a basic set of laser rate equations. The calculated spectra reproduce the measured spectral shapes and their progressive variations with detuning. Deviations in absolute values may be addressed to unknown internal parameters of the SOA. We conclude that the observed reshaping of the modulation response vs laser detuning is well-explained by the combined effects of gain-index coupling and detuned loading.

\end{abstract*}

\section{Introduction}
 
Diode lasers based on frequency selective feedback, such as from bulk diffraction gratings are well established in a wide range of applications including sensing ~\cite{sensing},  
metrology \cite{metrology, opticalclock, gardnergas}, 
or communications and integrated quantum photonics \cite{taballioneQuantum}. These lasers are presently being followed-up as implemented in fully integrated formats where low-loss photonic integrated circuits \cite{lowlossPIC} provide frequency selective and wavelength tunable feedback. A prominent example are extended cavity diode lasers (ECDLs) with feedback from highly frequency selective microring resonators in Vernier configuration \cite{VernerKomljenovic, VernierBoller}. Such integrated feedback approach can provide single-frequency operation with full spectral coverage across the entire gain-spectrum of the diode amplifier \cite{MatsumotoTunableLaser, NemotoTunableRing, HybridBlueKees, keesNature}, while enabling also mode-hop-free tuning across reference absorption lines \cite{AlbertModeHop, frentropnarrowlinewidth800nm}. A central advantage is that using microring resonators for frequency selection also extends the photon lifetime of the diode laser resonator to well beyond what is found in DFB or DBR lasers \cite{DBR}. The consequence is a significant reduction of the laser’s phase noise and short-term linewidth, also called intrinsic linewidth or Schawlow Townes limit \cite{LWguo, 40hzYouwen}. 


However, all the named applications also require long-term stability, which can only be achieved with active stabilization to suitable frequency references. So far there are only few reports of long-term stabilizing integrated ECDLs based on microring Vernier feedback. These experiments demonstrated highest levels of long-term frequency stability ranging from 12 MHz over 5 days \cite{AlbertStability} down to 60 Hz over 1 s \cite{SternStability}. Nevertheless, the modulation response function  of the used ECDLs was not characterized, thus largely unknown, although the so-called open-loop modulation transfer function of a laser plays a central role for designing a matching RF gain spectrum for the electronic servo loop, if maximum frequency stability is to be achieved \cite{riehlefrequencystandard}. Specifically, it is known that frequency-selective feedback introduces an intriguing modification of the diode laser's response to modulation of the pump current, in which the shape of the RF response spectrum becomes critically dependent on the fine-tuning of the laser frequency. The reason is to one part that modulating the pump current is associated with laser frequency changes, caused by  gain-index coupling as expressed via Henry’s linewidth enhancement factor \cite{LWHenry}. While this is convenient for fast tuning or stabilization of the laser frequency, there are further consequences. Due to using intracavity feedback from a narrowband Vernier mirror, to maintain single-mode oscillation, a narrow intrinsic linewidth and strong side mode suppression \cite{mahmudlu}, even a slight tuning of the laser frequency renders the laser's roundtrip loss frequency dependent, also called detuned loading.

More explicitly, if the laser is tuned slightly below the maximum feedback frequency, the roundtrip loss increases and the steady-state gain decreases. This gives rise to a lower refractive index in the gain medium which shortens the optical cavity length. A shortened cavity increases the laser frequency to some extent, i.e., part of the initial, negative detuning becomes undone by a positive self-tuning. Similarly, if any current modulation is applied, intended to modulate the laser output power, part of the modulation will become compensated, thus forming an additional mechanism that restores dynamic equilibrium. However, as the dynamics of the named processes involve finite time constants, some of which change with the detuning, the laser's RF modulation response spectra will become dependent on the fine-tuning of the laser. Qualitatively, the response at low modulation frequencies would be reduced as the described compensation dynamics can follow the modulation while at higher modulation frequencies the response can also be enhanced. 

The combined influence of gain-index coupling and detuned loading on the modulation response has first been predicted by Vahala and Yariv \cite{ColdrenYariv}. This was followed by a basic experimental observation with a Fabry-Perot diode laser, however, there the feedback was external to the laser cavity and broadband from a metallic mirror in a bulk setup \cite{ColdrenYariv2}. Also integrated diode lasers have been explored with slightly tunable intracavity Bragg or DFB structures that provide some tuning and moderate frequency selectivity \cite{ColdrenTunableLaser}. This included short-cavity Vernier feedback lasers based on two Bragg waveguides, however, the respective modulation response was not investigated.

 
Seen that microring resonators can provide much sharper filtering \cite{hertzlinewidth} and thus also a steeper dependence of cavity loading vs detuning, it can be expected that the modulation response of micro-ring-controlled diode lasers is particularly sensitive to tuning the laser frequency. A signature of this property is the observation that the narrowest linewidth of such ECDLs is observed when tuning the laser into the low-frequency wing of the Vernier filter feedback \cite{ringresonatorTran, YouwenThesis}. These expectations and observations make it important to investigate the modulation response of diode lasers that use feedback from microring resonators for single-frequency widely tunable operation.

In the following, based on preliminary experiments by some of us \cite{Karels2022} we present the first experimental investigation of the modulation response of such lasers. We show small-signal spectra of laser power modulation, also called intensity modulation (IM) obtained by superimposing the DC diode laser pump current with an AC (RF) component in the range of up to several GHz. Fine-tuning of the laser frequency vs the center frequency of feedback microring resonators is obtained with thermally induced changes of the laser cavity length. We observe significant reshaping of the modulation response spectra which are in qualitative agreement with a basic laser model using rate equations.\

\begin{figure}[htbp]
    \centering
    \includegraphics[width=0.9\textwidth]{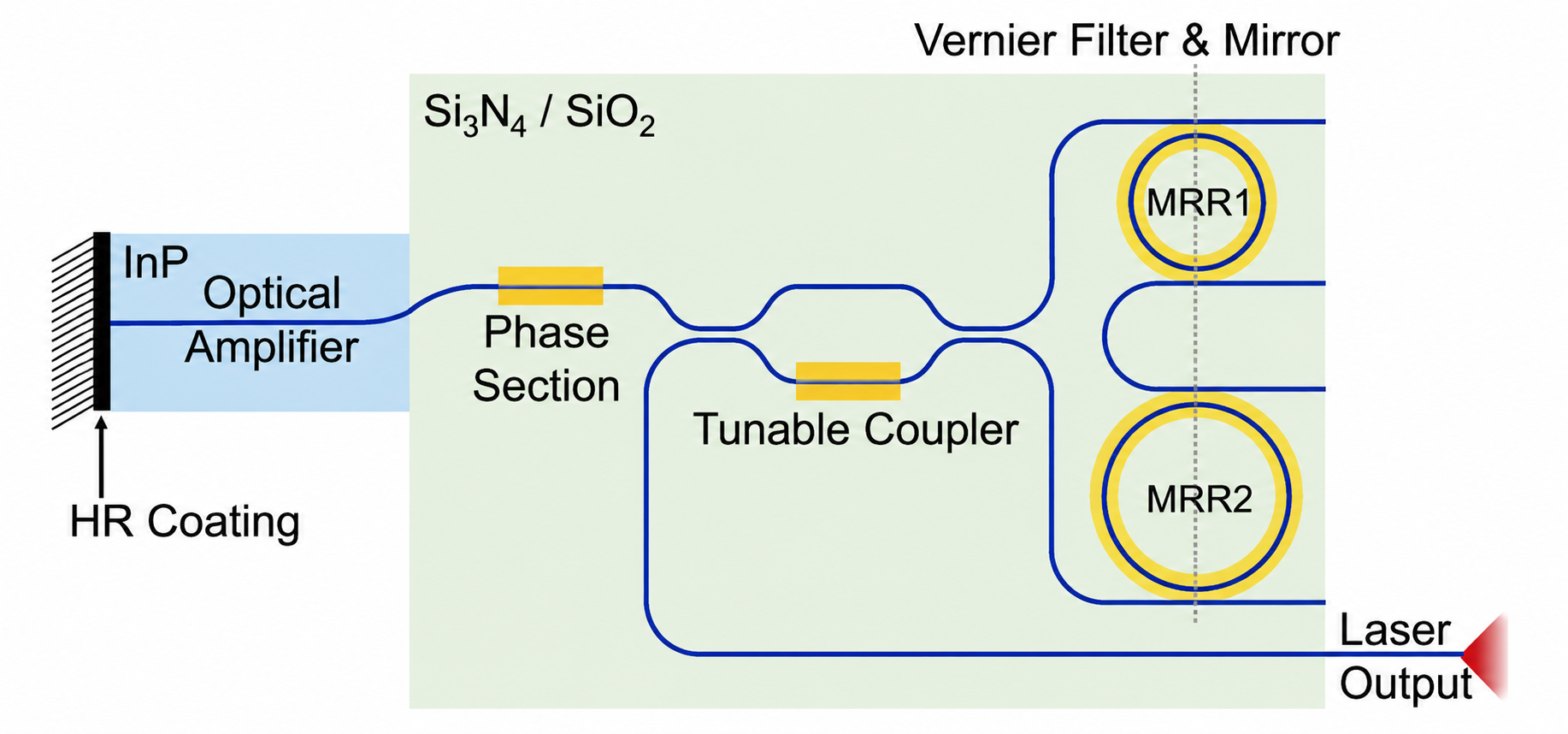}
    \caption{Hybrid integrated extended cavity diode laser. Light is generated by an InP optical amplifier chip which is highly reflective (HR) coated on its back facet and anti reflective coated (AR) on the front facet. Frequency selective feedback is provided with a $\mathrm{Si_3N_4}$ waveguide circuit in Vernier configuration based on two microring resonators (MRRs) with slightly diffrent radii. The feedback circuit is completed by a tunable coupler for output coupling and a phase section. Thermoelectric heaters (yellow) are used for adjusting the output coupling and laser wavelength. A polarization maintaining fiber is attached to the output waveguide.}
    \label{laserschemetic}
\end{figure}

The investigations make use of a hybrid integrated extended cavity diode laser (ECDL) \cite{OpticalComm2} as shown in Fig. \ref{laserschemetic}, following the approach presented in \cite{tworinglaser}. Optical gain at around 1.55 µm wavelength is provided by a 700 µm long InP double-pass multi-quantum-well semiconductor amplifier (SOA) fabricated by the Fraunhofer Henrich Hertz Institute (HHI). An anti-reflection coating and a $9^\circ$ tilt angle vs the facet normal suppresses undesired back reflections.

The laser feedback circuit is fabricated from asymmetric double-stripe (ADS) Si$_3$N$_4$ waveguides \cite{roeloffzenlowloss}, offering  propagation losses as low as 0.1 dB/cm. To impose single-mode oscillation, wide tunability, and cavity length extension for linewidth narrowing, two microring resonators (MRRs) in Vernier mirror configuration are implemented as frequency selective feedback elements. The microring resonators have a lengths of 850 and 860 $\mu$m, respectively. Taking into account the calculated waveguide group index, $n_g$, SiN=1.715, this corresponds to a free spectral range (FSR) of 205 and 203 GHz, respectively. The measured power coupling of each ring is $6\%$ \cite{Albertprivate_2026}, which provides a frequency selectivity of the Vernier filter of about 2.7 GHz (FWHM). When the laser frequency is at resonance, the light performs approximately 16 roundtrips per MRR, and the added lengths of the SOA, the bus waveguides and the resonators yield  an optical roundtrip length of the laser cavity of about 5 cm. For fine-tuning the laser frequency with respect to the Vernier filter feedback frequency, the  optical roundtrip length of the laser cavity can be adjusted with a so-called phase section. Outcoupling of light is provided by a tunable Mach-Zehnder interferometer (MZI). Tuning of the MZI, the MRRs, and the phase section is done with thin-film heaters to which digitally controlled voltages are applied. The resistance of the phase section heater is approximately 200 Ohm such that at 4.5 V the heating power is around 100 mW, corresponding to a phase shift on the order of $\pi/2$. The SOA and feedback circuit are hybrid integrated, i.e., permanently fixed relative to each other, and mounted on a Peltier element for stabilizing the temperature. Heater and diode pump currents are supplied via bonded electrical connections in a butterfly housing. A polarization maintaining fiber is bonded to the MZI output port.

\section{Measurement Setup}
\begin{figure}[htbp]
    \centering
    \includegraphics[width=0.9\textwidth]{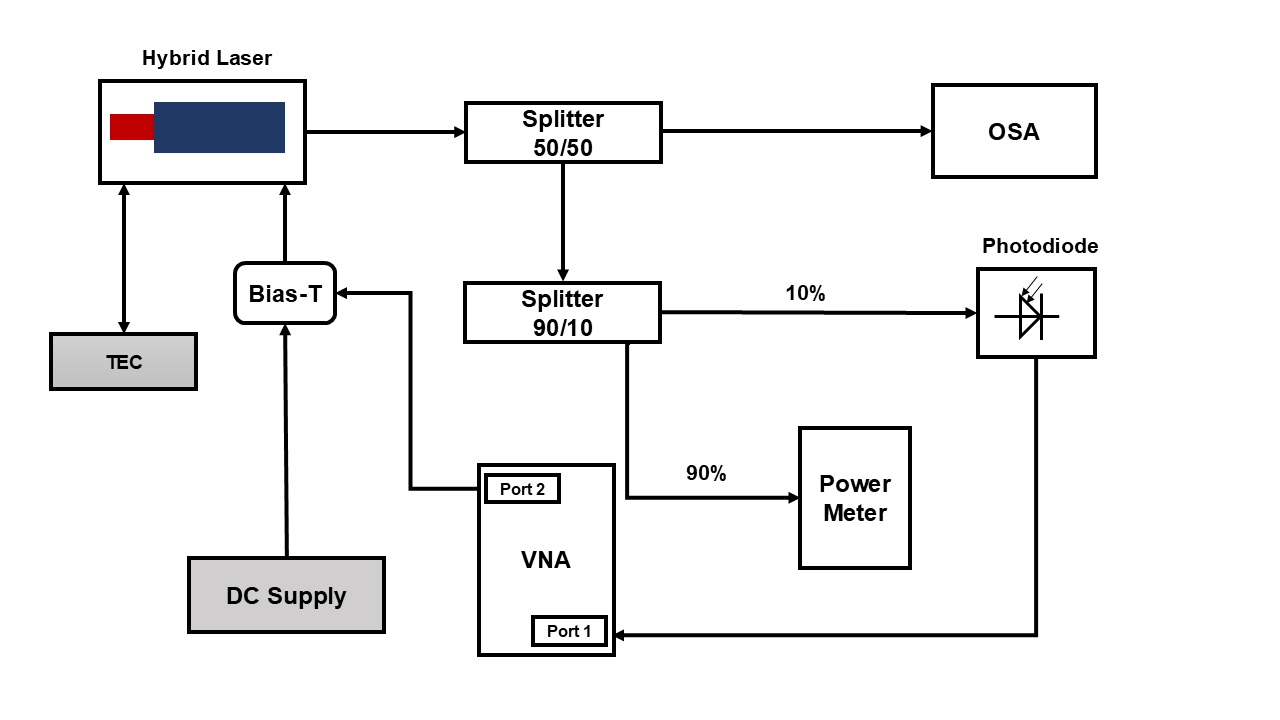}
    \caption{Experimental setup for measuring the power modulation response of the hybrid integrated diode laser with a vector network analyzer (VNA).}
    \label{Experimental setup}
\end{figure}

The experimental setup for laser operation and modulation measurements is shown in Fig. \ref{Experimental setup}. A diode laser driver (ILX Lightwave, LDX – 3207) delivers a low noise DC pump current. A servo controller is used (ILX Lightwave, LDT - 5910) to stabilize the temperature at $23 \pm 0.1~^\circ\mathrm{C}$. The output from the laser is directed to a 50\% fiber splitter (1550 ± 100 nm). One fraction is fed to a high-resolution optical spectrum analyzer (OSA, Finisar, WaveAnalyser 1550s, 150 MHz spectral resolution). The other fraction travels to a second fiber splitter which sends $10 \%$ of the light to a fast photodiode (Discovery Semiconductors, DSCR401-HG, 20 GHz bandwidth). The photodiode is connected to the input port 1 of  a Vector Network Analyser (VNA, Keysight, P9375A). The other fraction is sent to a power meter (Thorlabs, PM100D). For diode laser current modulation the RF current output from port 2 of the VNA is added to the DC pump current via a Bias-T (Mini-Circuits, ZFBT, 10 MHz-6 GHz).

The analyzer is set to record the $S_{12}$-signal, which is the RF power received at port 1 (as photodiode current) divided by the RF modulation power made available at port 2 (then sent to the diode laser via the bias-T).

To interpret the $S_{12}$-response spectra we note that the amplitude of the detected AC photocurrent (being proportional to the laser output power) enters squared in the power received at port 1. On the other hand, the modulation current exiting port 2 is a square-root function of the modulation power at that port. 
The measured $S_{12}$-spectra are thus proportional to the square of the laser's current-to-optical-power response. An undesired contribution to the $S_{12}$-spectra is low-pass filtering of the diode current through parasitic inductances and capacitances, such as introduced by the SOA bond wires and the SOA's pn junction. The low-pass RF filtering can be described by a current transfer function $F_{I}(\omega)$ that decreases the RF current amplitude in the SOA junction with increasing modulation frequency $\omega$. Finally, an $S_{12}$-measurement may also show RF crosstalk. Therefore, in a single $S_{12}$-measurement it is difficult to distinguish the diode laser's current-to-optical modulation response from low-pass filtering and RF pickup. To address this problem, after presenting the measured $(S_{12})$ modulation spectra, we focus instead on the ratios of the response spectra, in which the effects of circuit transmission and RF pickup are expected to cancel. 

\section{Basic Laser Characterization}
For a characterization of the laser output power in DC operation, the laser wavelength is set to the center of the gain profile near 1.55 µm. This is achieved by tuning one of the MRRs which induces spectral mode hops in steps of the free spectral range (FSR) of the other MRR. Next, the output power is maximized with fine adjustment of the MRRs, to ensure that their resonance frequencies overlap well to form a single-peaked Vernier feedback resonance. Also the phase section is tuned for maximizing the output power, which tunes the generated laser frequency to the center of the Vernier resonance. These steps were repeated for various settings of the tunable coupler to minimize the threshold current and maximize the output power.

\begin{figure}[htbp]
    \centering

    \begin{minipage}[b]{0.48\textwidth}
        \centering
        \includegraphics[width=\textwidth]{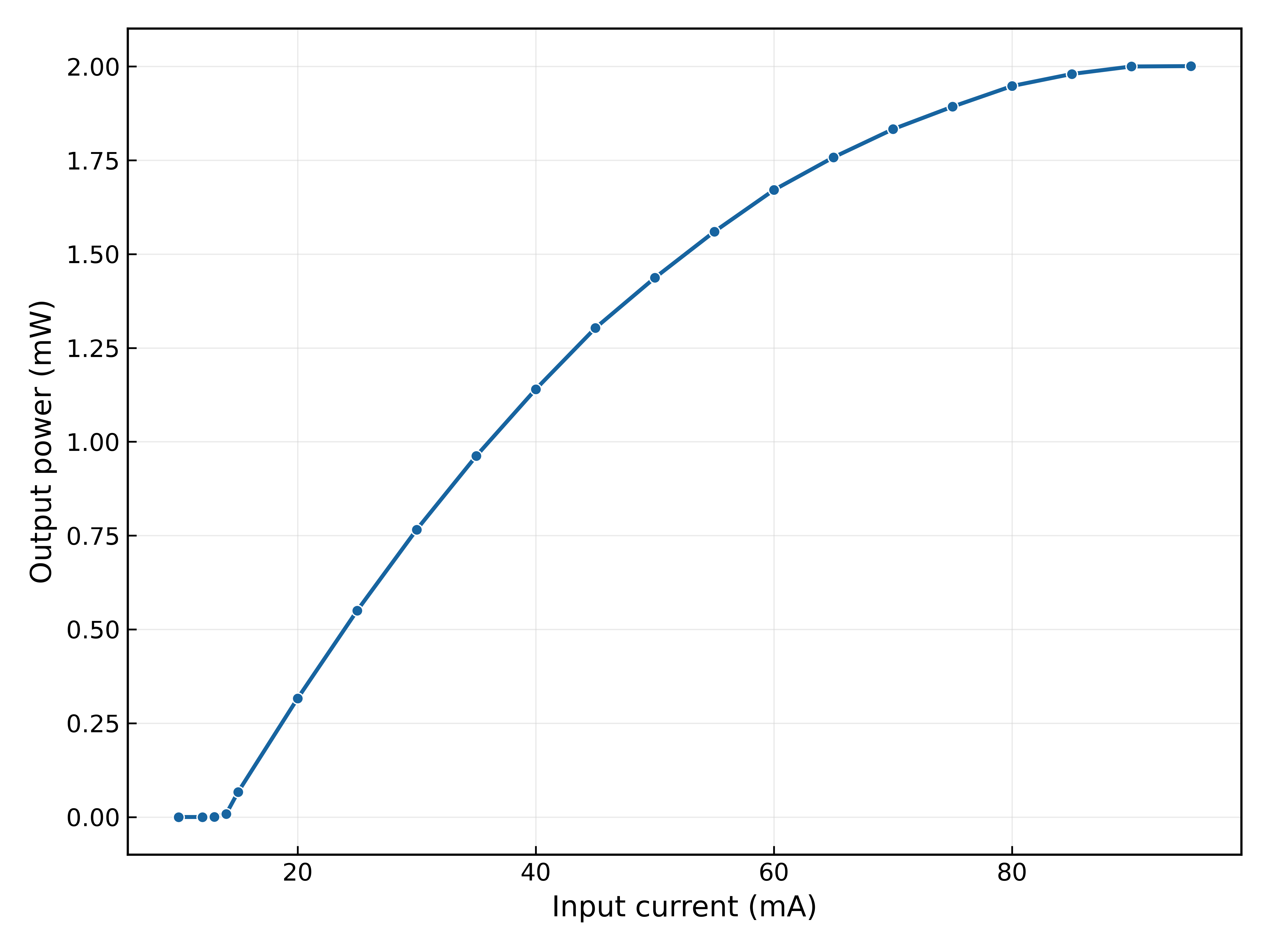}
    \end{minipage}
    \hfill
    \begin{minipage}[b]{0.48\textwidth}
        \centering
        \includegraphics[width=\textwidth]{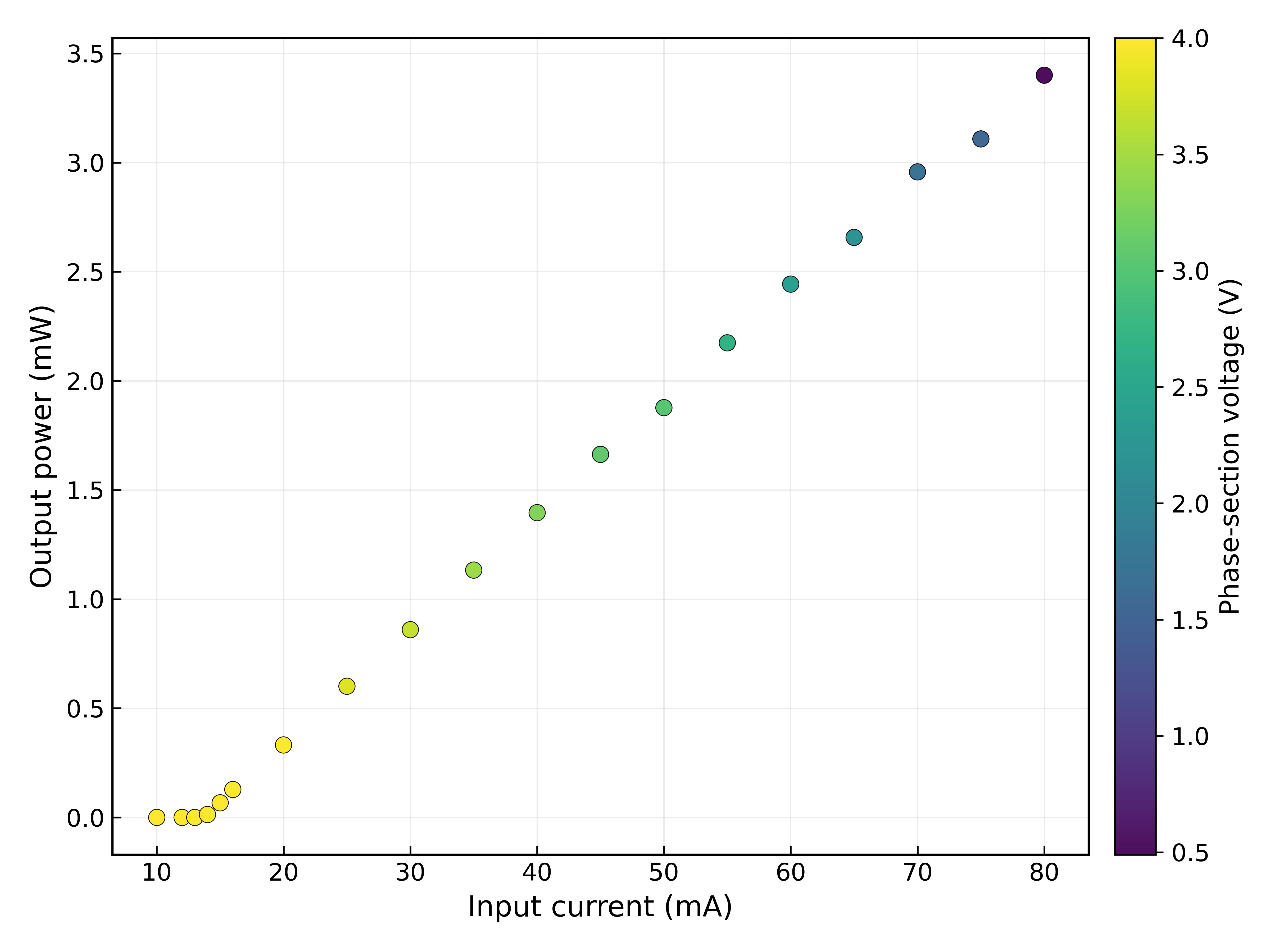}
    \end{minipage}

    \caption{a)  Detected output power vs increasing pump current while maintaining a constant phase section voltage. b) Repeated measurement while gradually reducing the phase section voltage from 4.5 to 0 V, to maintain a constant wavelength of 1.559 nm.}
    \label{input vs output}
\end{figure}

With these settings, as shown in Fig. \ref{input vs output}, the detected output power was recorded vs increasing pump current up to 100 mA, where the output stopped growing. During the measurement the phase section was not tuned. The data reveal a laser threshold current of around 12 mA and a maximum detected output power of 2 mW. Based on an estimated chip-to-fiber coupling of $90\%$ and taking the fiber splitters into account, this corresponds to an on-chip output of about 4.8 mW.

It can be seen that the output power follows a linear increase only for a small current range above threshold before it smoothly saturates to its maximum at around 90 to 95 mA pump current. This can be addressed to a rising temperature in the SOA \cite{AMemon} due to Ohmic losses. Via the thermo-optic effect, the refractive index in the SOA increases, and with it also the roundtrip phase and optical length of the laser cavity. The laser output then tunes into the low-frequency wing of the Vernier feedback resonance which increases the laser's passive roundtrip loss due to bypassing an increasing fraction of the intracavity power at the MRRs couplers. 

A quantitative prediction and controlling such thermal detuning remains difficult, however, it can be compensated experimentally. We achieved this by reducing the roundtrip phase via lowering the heater voltage at the phase section, while the pump current is increased. Specifically, we reduced the phase section shift such that the laser output frequency remained constant as monitored by the high-resolution OSA. Figure \ref{input vs output}b, shows a second recording of the laser output power vs increasing diode pump current, while the phase section voltage is reduced to keep the laser wavelength constant. It can be seen that, above threshold, the output power grows to good approximation linearly with the pump current. With the described technique, the maximum on-chip output power increased to about 7.9 mW , which corresponds to a slope efficiency of 0.12 mW/mA.
   
\section{Results and Discussion}

\subsection{Modulation response vs pump current}
\begin{figure}[htbp]
    \centering
    \includegraphics[width=0.9\textwidth]{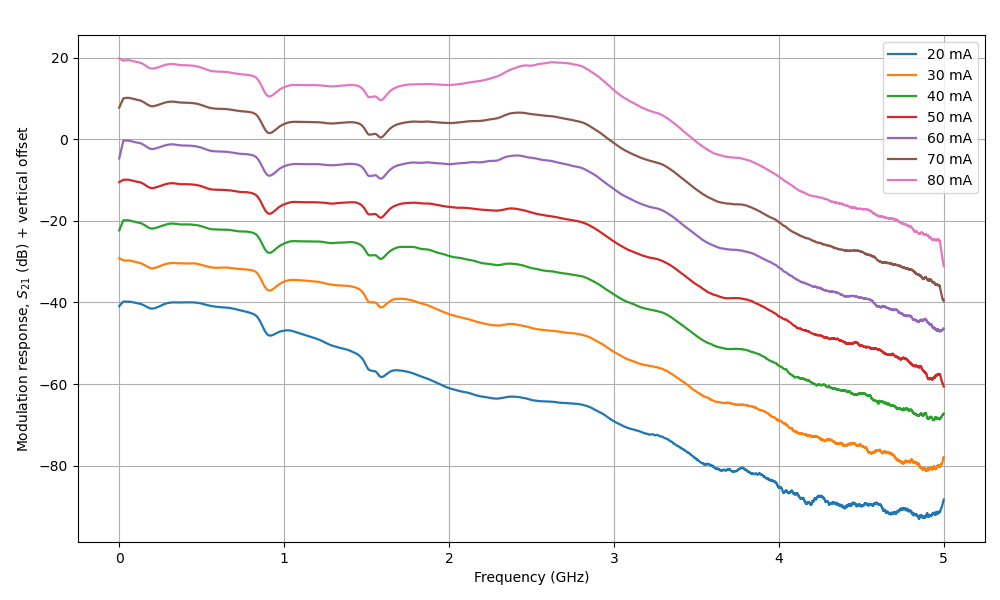}
    \caption{Intensity modulation response of the laser measured at different pump currents. To improve visibility, the traces are vertically separated from the lowest by multiples of a 10-dB offset.}
    \label{fig:modulation_responsevsI}
\end{figure}

To discriminate between the laser-dynamic response, such as its relaxation oscillation resonance vs other features (low-pass RF filtering, RF resonances and pickup), we recorded $S_{12}$-spectra for stepwise increasing DC pump currents. For remaining in the regime of linear response, the VNA was set to a small modulation power of 0 dBm. The laser frequency was kept at Vernier resonance by adjusting the phase section for maximum output power. As shown in Fig. \ref{fig:modulation_responsevsI}, with weakest pumping the response up to 300 MHz appears approximately flat, apart from some spectral variations, followed by a steady decrease. Stronger pumping with up to 50 mA increases the response between 1 and 2.5 GHz, forming a weak and broad shoulder. Further increased pumping gives rise to a spectral peak that shifts upwards in frequency to about 2.7 GHz. These observations let us identify the upshifting peak as due to resonant enhancement by the laser's relaxation oscillation dynamics \cite{VahalaRelaxationResonance}. Beyond the laser's relaxation oscillation resonance, the decrease is rather steep (up to 160 dB per frequency decade between 2.5 and 5 GHz with 80 mA pumping). For comparison, a diode laser's intrinsic current-to-output power modulation rolls off only with 20 dB/decade, corresponding to 40 dB/decade in a $S_{12}$-measurement. This shows that at high frequencies the RF current modulation amplitude is strongly reduced by the electrical circuit. The finer features, such as around 0.8 and 1.6 GHz, or the weaker spectral variations between 3 and 5 GHz were observed in all spectra, independent of the pump current and laser tuning. This indicates that they originate from the electrical circuit as well, rather than from the laser response.
   
\subsection{Modulation response vs. phase section tuning}
\begin{figure}[htbp]
    \centering

    \begin{minipage}[b]{0.48\textwidth}
        \centering
        \includegraphics[width=\textwidth]{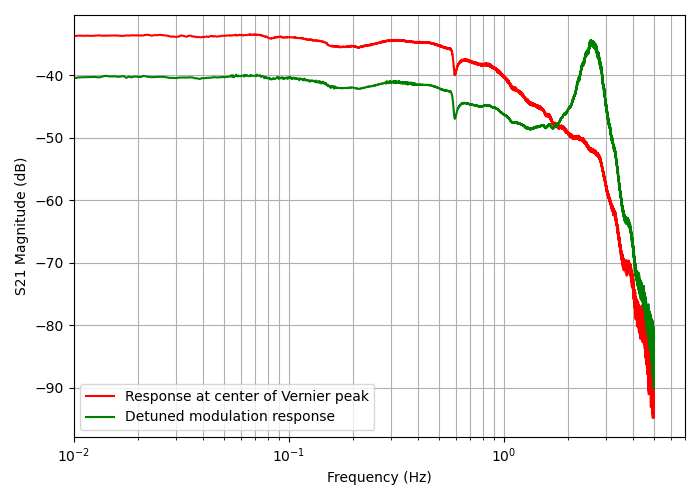}
    \end{minipage}
    \hfill
    \begin{minipage}[b]{0.48\textwidth}
        \centering
        \includegraphics[width=\textwidth]{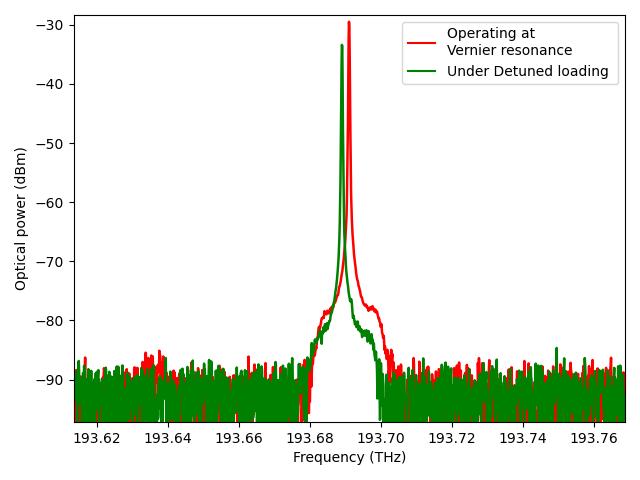}	
    \end{minipage}

    \caption{a) Modulation response and optical spectra of the laser at 80 mA pump current operating at two slightly different light frequencies: The red and green traces show, respectively, the response when operating at Vernier resonance or when tuning the laser into the lower wing of the Vernier resonance. b) Respective optical spectra (recorded with the modulation current turned off). The detuning from Vernier resonance amounts to -2.0 GHz}
    \label{Modulation response vs. phase section tuning}
\end{figure}

In the following, we present investigations that show, the first time for integrated Vernier lasers with highly frequency selective feedback, how the measured modulation response changes with detuning the light frequency. Using the same current modulation and DC  current, Fig.\ref{Modulation response vs. phase section tuning} compares the response when the laser is tuned to Vernier resonance (red trace), and when detuned into the lower-frequency wing of the Vernier resonance (green trace). Vernier resonance was established by maximimizing the output via phase section tuning as described above. The corresponding laser frequency was measured with the spectrum analyzer (see the peak in the red trace in Fig. \ref{Modulation response vs. phase section tuning}b). 

Next, we tuned the laser to a slightly lower frequency. The amount of detuning was determined as -2.0 GHz using a second recording of the optical spectrum (green trace in Fig. \ref{Modulation response vs. phase section tuning}b). This value corresponds to laser oscillation near the middle of the lower wing of the Vernier mirror resonance. The operation under detuned loading can also be recognized via a several-dB reduced output power, caused by increased passive roundtrip losses due to reduced Vernier feedback.

The corresponding $S_{12}$-spectrum (green trace in Fig. \ref{Modulation response vs. phase section tuning}) reveals that the modulation response is rather different from resonant feedback, even with a relatively small frequency shift of -2.0 GHz: The response is reduced throughout the entire lower-RF range, while there is a strong enhancement around 2.6 GHz, in the form of a relaxation oscillation resonance. This implies that for optimum electronic frequency stabilization of microring-based diode lasers it would be important to perform a tuning-dependent characterization as in Fig. \ref{fig:modulation_responsevsI}.

Our investigation may be compared with an early observation of modulation enhancement \cite{VahalaDetunedLoading}, though realized in a different feedback setting. Those experiments used a non-tunable Fabry-Perot (FP) laser with a short and lossy cavity giving rise to laser emission with larger bandwidth. To avoid multi-mode oscillation, laser cavity-external and spectrally broadband feedback from a mirror was used. Slight repositioning with an alignment stage then changed the RF modulation response in the range between 1.5 and 2.5 GHz. Our investigations are different because we use cavity-internal feedback while our feedback mirror spectrum is narrowband. The other significant difference is the technological relevance. We investigate a laser capable of wide \cite{GuoECDL} and mode-hop-free \cite{AlbertModeHop} tuning, with orders of magnitude longer resonators for sub-kHz intrinsic linewidths \cite{VernierBoller}, with an integrated and packaged format suitable for applications.
\begin{figure}[htbp]
    \centering
    \includegraphics[width=0.8\textwidth]{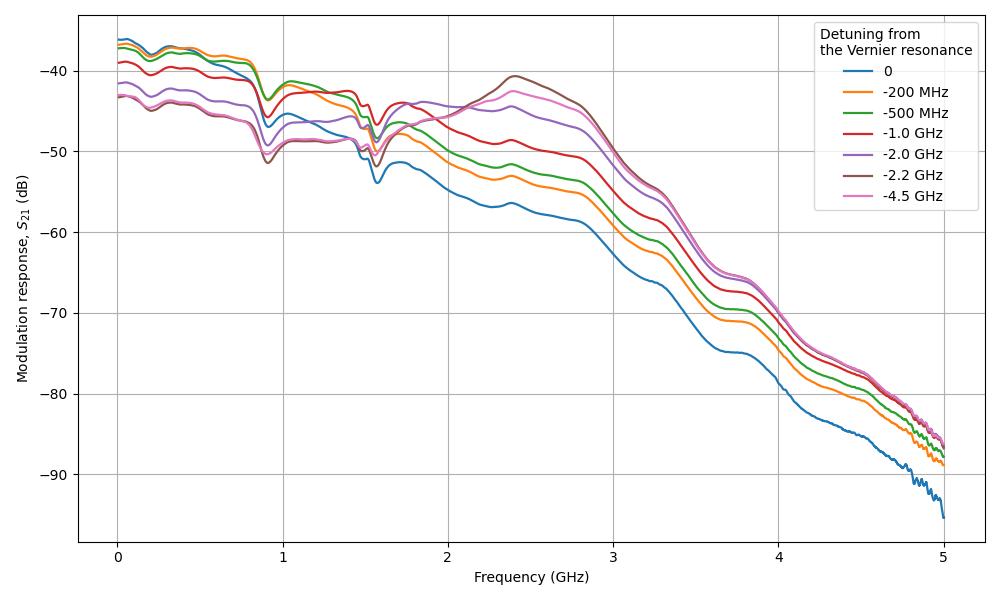}
    \caption{Modulation response measured with different detunings of the laser frequency from Vernier resonance.}
    \label{Detuning from the Vernier Resonance}
\end{figure}

To investigate the effect of detuning on modulation response more systematically, we recorded a series of response spectra by stepwise increasing the phase section heating and measuring the laser frequency at each step, see Fig. \ref{Detuning from the Vernier Resonance}. Tuned to Vernier resonance, i.e., zero detuning (blue trace), the laser exhibits its biggest response, though only at low frequencies, while at high frequencies the response is weakest. Upon lowering the light frequencies, the modulation response decreases at low frequencies, but it increases at higher frequencies, by re-shaping from a weak shoulder into a peak around 2 to 3 GHz. Further detuning lowers the response again.
\section{Quantitative discussion}

The measurements seen in Fig. \ref{Detuning from the Vernier Resonance} confirm the changes of the modulation response presented in Fig. \ref{Modulation response vs. phase section tuning}a to more detail. However, the various features originating from the electronic modulation circuit obstruct a more quantitative discussion of the underlying laser dynamics. To separate which features do depend on phase tuning and thus can be addressed to the laser response, we applied a normalization. This was carried out by dividing the six spectra with non-zero detuning by the spectrum with zero detuning, i.e., the blue trace in Fig. \ref{Detuning from the Vernier Resonance} was taken as the reference spectrum for the other traces.

\begin{figure}[htbp]
    \centering
    \includegraphics[width=0.95\textwidth]{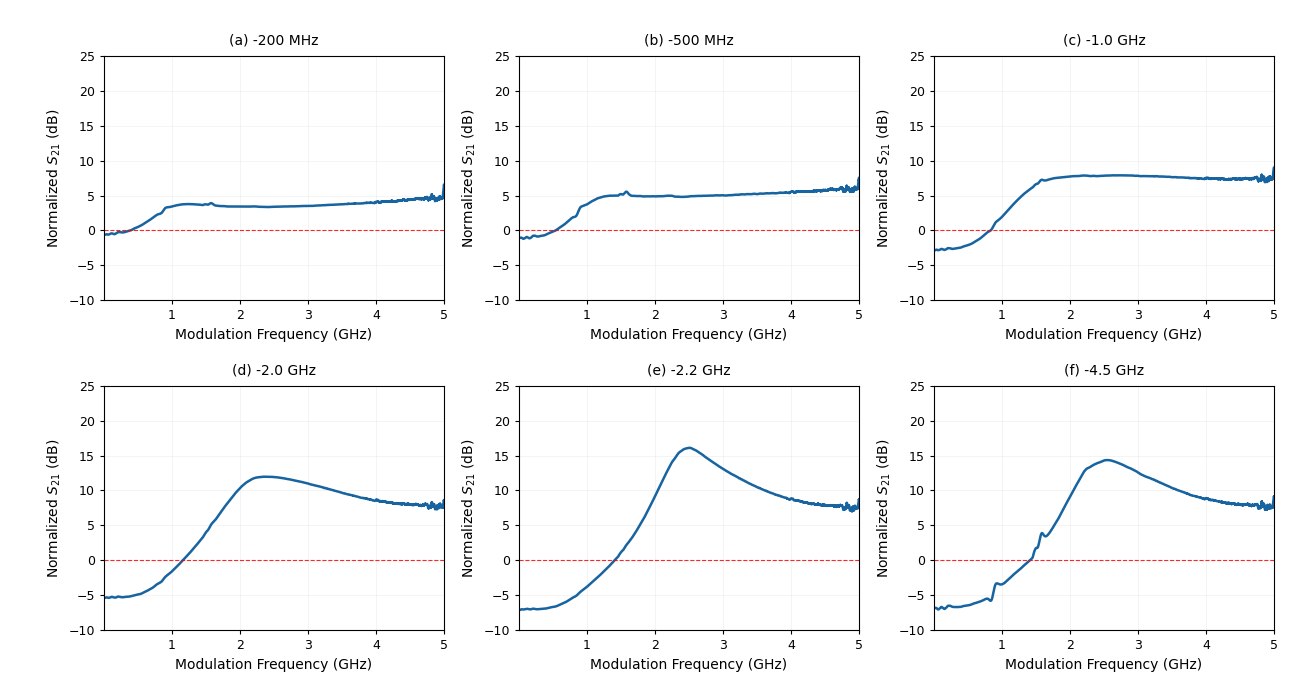}

    \caption{Modulation response measured at various detunings from the Vernier resonant feedback. All spectra are normalized to the modulation response measured at the Vernier resonance. The red horizontal line marks the 0 dB reference level.}
    \label{Normalized exp plots with Vernier center freq}
\end{figure}

The normalized experimental spectra are presented in Fig.\ref{Normalized exp plots with Vernier center freq}. It shows that all of the supposedly electronic features are indeed removed, revealing that the laser's optical modulation response varies smoothly with frequency and also shows a systematic and gradual reshaping vs. detuning from Vernier resonance. Specifically, when the amount of detuning is increased deeper into the lower wing of the Vernier resonance, the modulation response at low frequencies first becomes smaller, from slightly below 0 dB at -200, and -500 MHz detuning to its lowest values near -7.5 dB at -2.2 and -4.5 GHz detuning. One can also observe that the shape of the spectra first shows shallow maxima located at progressively increasing modulation frequency, i.e., at 1.0, 1.1, 1.5 and 2.2 GHz (detunings of -200, and -500 MHz resp.). At further detuning (-2.0 GHz and -2.2 GHz) the modulation response reshapes into clear and narrower peaks located at further increasing modulation frequencies (2.3 and 2.5 GHz, resp.).
The maximum modulation enhancement increases with detuning, from approximately $4$--$5~\mathrm{dB}$ at $-200~\mathrm{MHz}$ to about $16$-$16.5~\mathrm{dB}$ at $-2.2~\mathrm{GHz}$. For the largest detuning of $-4.5~\mathrm{GHz}$, the enhancement peak becomes broader and slightly weaker, reaching approximately $14$--$15~\mathrm{dB}$, while the low-frequency response rises again compared with the smaller detuning cases.

These observations may be qualitatively understood as described in the introduction and according to \cite{VahalaDetunedLoading, AgrawalHenry}. The simultaneous presence of gain-index coupling and detuned loading provides the laser with an additional restoring mechanism pushing the laser back to its steady-state equilibrium, while stronger restoring should lead to faster relaxation than what is expected from standard relaxation oscillation alone. This would explain why the frequency of relaxation oscillation, seen as the peaks in the modulation spectra moves up to higher frequencies when tuning into the lower-frequency wing. And if the relaxation oscillation frequencies shifts upwards, so does the response in the high-frequency wing of the relaxation oscillation resonance. For modulation much slower than the relaxation oscillation frequency, where the gain-index and  detuned-loading feedback loop is sufficiently fast to counteract modulation-induced power changes, the modulation response should be smaller than without detuning. Such low-frequency suppression can be seen in the experimental spectra as well.

\section{Comparison with rate equations}

To provide also some quantitative comparison with a simple diode laser model, we numerically integrated the rate equations in the single-mode, mean-field, and slowly varying envelope approximations.

\begin{align}
\frac{dE(t)}{dt} &=
\left[
\frac{\Gamma\!\left(\omega\right)\left(1+i\alpha\right)}{2}G_N(t)
-
\frac{1}{2\tau_p\!\left(\omega\right)}
\right]E(t),
\label{eq:field_rate}
\\
\frac{dN(t)}{dt} &=
\frac{I(t)}{eV}
-
\frac{N(t)}{\tau_n}
-
G_N(t)\left|E(t)\right|^2
\label{eq:carrier_rate}
\end{align}

Equation~\eqref{eq:field_rate} describes the temporal evolution of the complex-valued intracavity electric-field envelope $E(t)$ in $A(t)=E(t)\cdot exp(i\omega_0 \cdot t)$, where $A(t)$ is the electric field density and $\omega_0$ is a constant carrier reference frequency. $E(t)$ is subject to amplification via the inversion-dependent gain coefficient $G_N(t)=g_0\left[N(t)-N_{tr}\right]$, while the total (active and passive) intracavity loss rate is expressed via the photon lifetime $\tau_{p}$. Gain-index coupling is modeled via Henry's linewidth enhancement factor $\alpha$. The laser frequency dependence of the confinement factor ($\Gamma$) and the photon lifetime is calculated as described below.

The laser frequency $\omega$ is expected to change dynamically via two contributions. The first is that, proportional to Henry's factor, any change of the carrier density $N$ caused by modulating the pump current $I(t)$, or through relaxation oscillation, changes the SOA's refractive index as well. This tunes the optical cavity length and with it also the laser frequency. The second contribution arises from the frequency dependent reflectivity of the Vernier mirror: If there is a change of the light frequency as described, this also modifies the overall roundtrip loss. In response, the steady-state gain will change, letting the carrier density settle towards a new value, thus causing an additional frequency tuning. We model these effects by evaluating the laser's instantaneous frequency from the field envelope as $\omega(t)=\frac{d}{dt}\arg\!\left[E(t)\right] + \omega_0$. The instantaneous values for $\Gamma(\omega)$ and $\tau_p(\omega)$ are then obtained with expression as described in \cite{Rimoldi2022} or \cite{CuccoSelfQSwitching2026}.

The dynamical changes of the carrier density $N(t)$ are given by Eq.~\eqref{eq:carrier_rate}, while the pump current $I(t)$ injected into the active volume $V$ increases the density, carrier depletion is given by stimulated emission, proportional to $E(t)^2$) and by spontaneous emission, expressed as carrier lifetime $\tau_n$.

\begin{table}[htbp]
\centering
\caption{Parameters used in the Vernier laser rate-equation model. Most internal SOA parameter values are taken from Ref.~\cite{ColdrenBook}.}
\label{tab:model_parameters}

\begingroup
\small
\renewcommand{\arraystretch}{1.12}

\begin{tabularx}{\linewidth}{@{}ll>{\raggedright\arraybackslash}X@{}}
\hline
\textbf{Parameter} & \textbf{Value} & \textbf{Description} \\
\hline

$q$ & $1.60\times10^{-19}\,\mathrm{C}$ & Electron charge \\
$c$ & $3\times10^{8}\,\mathrm{m/s}$ & Speed of light in vacuum \\
$h$ & $6.63\times10^{-34}\,\mathrm{J\,s}$ & Planck constant \\

$I_{p}$ & $14\,\mathrm{mA}$ & External DC pump current \\
$\eta_p$ & $0.8$ & Current injection efficiency \\
$P_{th}$ & $6\,\mathrm{mA}$ & Threshold current at Vernier resonance \\
$m$ & $0.01$ & Current modulation index \\

$\alpha$ & $5.0$ & Linewidth enhancement factor \\
$n_{g,\mathrm{SOA}}$ & $3.8$ & SOA group index \\
$n_{g,\mathrm{SiN}}$ & $1.9$ & SiN waveguide group index \\

$A$ & $0.0\times10^{8}\,\mathrm{s}^{-1}$ & Non-radiative recombination coefficient \\
$B$ & $0.3\times10^{-16}\,\mathrm{m}^{3}/\mathrm{s}$ & Radiative recombination coefficient \\
$C$ & $3.0\times10^{-41}\,\mathrm{m}^{6}/\mathrm{s}$ & Auger recombination coefficient \\

$g_{0N}$ & $4.0\times10^{5}\,\mathrm{m}^{-1}$ & Material gain coefficient \\
$N_{\mathrm{tr}}$ & $3.30\times10^{24}\,\mathrm{m}^{-3}$ & Transparency carrier density \\
$a_{\mathrm{diff}}$ & $1.21\times10^{-19}\,\mathrm{m}^{2}$ & Differential gain coefficient \\

$L_{\mathrm{SOA}}$ & $700\,\mu\mathrm{m}$ & SOA length \\
$L_{\mathrm{bus}}$ & $500\,\mu\mathrm{m}$ & Passive bus waveguide length \\
$N_{\mathrm{QW}}$ & $10$ & Number of quantum wells \\
$h_{\mathrm{QW}}$ & $3\,\mathrm{nm}$ & Quantum well thickness \\
$w_{\mathrm{QW}}$ & $1.0\,\mu\mathrm{m}$ & Quantum well width \\

$h_{\mathrm{mode}}$ & $0.3\,\mu\mathrm{m}$ & SOA-internal optical mode height \\
$w_{\mathrm{mode}}$ & $1.0\,\mu\mathrm{m}$ & SOA-internal optical mode width \\

$\alpha_{\mathrm{SOA}}$ & $1900\,\mathrm{m}^{-1}$ & SOA loss coefficient \\
$\alpha_{\mathrm{SiN}}$ & $3.5\,\mathrm{m}^{-1}$ & SiN loss coefficient \\

$\omega_0$ & $1.22\times10^{15}\,\mathrm{rad/s}$ & Carrier frequency ($\lambda_0=1.55\,\mu\mathrm{m}$) \\
$\gamma_V$ & $12.73\times10^{9}\,\mathrm{rad/s}$ & Vernier bandwidth (HWHM) \\
$R_{V0}$ & $0.99$ & Peak Vernier mirror reflectivity \\

$T_{\mathrm{MZI}}$ & $0.61$ & MZI output transmission \\
$R_{\mathrm{HR}}$ & $0.95$ & HR facet reflectivity \\
$T_c$ & $0.90$ & Chip-to-chip transmission \\

\hline
\end{tabularx}

\endgroup
\end{table}

\par
The frequency dependence of the confinement factor $\Gamma(\omega)$ can be understood as follows. Without narrowband feedback, $\Gamma$ would be a constant, quantifying the ratio of the amplifying quantum well volume and a fixed volume of the laser mode. Here, due to the narrow bandwidth of the Vernier mirror, only the active volume remains constant, while the mode volume changes. If the laser frequency detunes from Vernier resonance, the number of roundtrips in the microring resonators is reduced, such that the laser cavity becomes optically shorter. With a shrinking cavity length also the mode volume decreases, letting the confinement factor become bigger. Consequently, the temporal rate of field amplification grows, as well as the impact of the $\alpha$-factor on the laser frequency \cite{Fleming1981}. The second frequency dependence concerns the photon lifetime  $\tau_p$ which is proportional to the laser cavity roundtrip time and inversely proportional to the roundtrip loss. If the laser frequency detunes from Vernier resonance, the roundtrip time decreases due to a shorter cavity length, while the passive rountrip loss grows due to reduced Vernier mirror feedback. Both effects reduce the photon lifetime.

We note that our equations are similar to those used in an early algebraic approach \cite{AgrawalHenry}, whereas here we use fewer approximations by taking into account also the frequency dependent gain saturation arising from the frequency dependent optical loss rate. We also note that the first and more recent modeling of the present type of laser and its modulation response was based on solving the more complex time-delayed algebraic differential equations with numerical integration \cite{Rimoldi2022}. With that model, two of us showed that narrowband feedback also causes a low-pass RF filtering of the modulation response: If the modulation frequency becomes comparable or is higher than the Vernier mirror bandwidth, the optical sidebands generated in the SOA receive less feedback than the carrier, as their optical frequencies lie outside the Vernier mirror's reflectivity spectrum. The simple model we use here does not contain this effect and may thus display a response that is too high for modulation frequencies at and beyond the experimental feedback bandwidth of 2.7 GHz.   
\par
\begin{figure}
    \centering
    \includegraphics[width=0.8\linewidth]{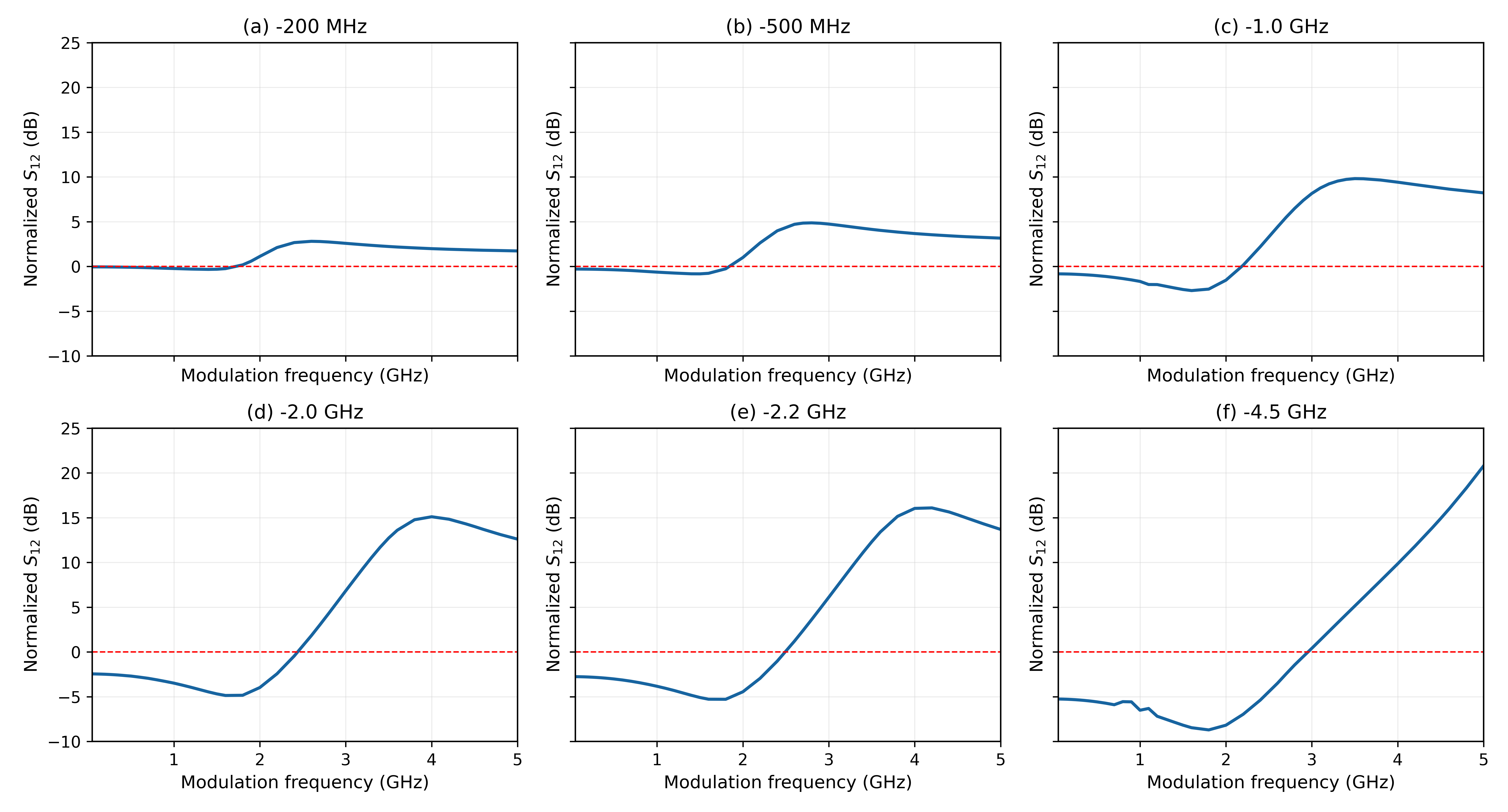}
    \caption{Normalized modulation response calculated with Eqs.1 and 2, using the parameters in Tab.~\ref{tab:model_parameters}, for various detunings of the laser frequency below the resonance frequency of the Vernier feedback mirror}
\label{simulated}
\end{figure}

The rate equations are integrated using Euler's method with the parameters given in Tab.~\ref{tab:model_parameters}. For a basic comparison with the experimental spectra, we used a set of typical parameters for InP multi-quantum well diode lasers \cite{ColdrenBook}, while the Vernier mirror bandwidth and its maximum reflectivity are taken from our waveguide design and foundry specifications.
To calculate the modulation response at the detunings from Vernier resonance as used in the experiments, we proceed as follows. First we chose the Vernier resonance frequency to lie well above the carrier reference frequency (e.g., a few tens of GHz). With this Vernier offset frequency we use numerical integration to observe towards which output frequency the laser dynamics converges. The observed dynamics, starting from initial values near steady state, comprises damped relaxation oscillations of the electric field and carrier density as well as damped oscillation of the light frequency. For convergence towards an intended detuning from Vernier resonance, the integration is repeated with stepwise reducing the Vernier offset frequency. This approach mimics the experimental phase section tuning of the laser frequency into the wing of the Vernier resonance.

Once a desired steady-state detuning is achieved, a weak sinusoidal RF modulation current (smaller than 1\%) is added to the DC pump current, and the modulation amplitude of the output power is calculated for a set of modulation frequencies in the range of $2\pi\cdot$10 MHz to $2\pi\cdot$5 GHz. The response spectrum $S_{12}(\omega)$, as would be displayed by the VNA, is given by $S_{12}$$(\omega)=[(\Delta P_{L}(\omega))/(\Delta I_{L})]^{2}\cdot F_{I}(\omega)^{2}$ $\eta_{PD}^{2}$, where $\Delta P_{L}$ is the optical power modulation amplitude, $\Delta I_{L}$ the frequency independent RF current amplitude provided at the VNA exit, $F_{I}(\omega)$ the RF low-pass current filter spectrum of components in the modulation circuit, and $\eta_{PD}$ the responsivity of the photodiode detection. Such absolute prediction of $S_{12}$$(\omega)$ is, however, difficult due to insufficient knowledge about the latter two factors. To avoid this difficulty, we present normalized spectra again, i.e., we divide the $S_{12}$ spectra calculated for operation in the lower wing of the Vernier resonance by the $S_{12}$ spectrum calculated at Vernier resonance.

Figure \ref{simulated} shows the normalized modulation response calculated for the six detuning values that were also used in the experiment. It can be seen that with an increasing detuning the simulated spectra show a peak that shifts toward higher modulation frequencies. The shift is accompanied by successively stronger suppression of the low-frequency response while the response at higher modulation frequencies becomes bigger. For the biggest detuning of 4.5 GHz, no distinct maximum can be seen because the maximum response shifted out of the 5-GHz wide plotting range, where experimental data were recorded.

\subsection{Discussion}
A comparison of the measured and calculated spectra shows that the model, though very basic, reproduces most main features and trends. As in the experiments, when increasing the detuning from Vernier resonance the model predicts a growing modulation response while the maximum response shifts towards higher modulation frequencies, particularly in the simulation. Also with increasing detuning, both experiment and simulation show a growing suppression of the modulation response at low frequencies, where the response is almost flat. These similarities indicate that implementing the effects of narrowband feedback with a frequency dependent confinement factor and photon lifetime captures the principal aspects of the modulation dynamics.

On the other hand, clear differences remain, especially in a quantitative comparison. For larger detunings, the experimental response at low modulation frequencies is more strongly suppressed than predicted by the model. For example, at detunings of $2.0~\mathrm{GHz}$ and $2.2~\mathrm{GHz}$, the calculated response at a modulation frequency of approximately $0.5~\mathrm{GHz}$ is about $2$--$4~\mathrm{dB}$ higher than the corresponding experimental response. The agreement is better when comparing the maximum modulation-response enhancement. At the smallest detuning shown, the calculated maximum enhancement is approximately $3~\mathrm{dB}$, compared with $4~\mathrm{dB}$ experimentally. At a detuning of $2.0~\mathrm{GHz}$, the calculated maximum enhancement is approximately $15~\mathrm{dB}$, compared with $12~\mathrm{dB}$ experimentally, while at $2.2~\mathrm{GHz}$ detuning, both the calculated and experimental spectra reach a maximum enhancement of approximately $16~\mathrm{dB}$. Despite this agreement in the magnitude of the maximum enhancement, differences remain in the frequencies at which these maxima occur. For detunings of $2.0~\mathrm{GHz}$ and $2.2~\mathrm{GHz}$, the calculated maxima occur at approximately $1.6$--$1.8$ times higher modulation frequencies than the experimentally observed maxima.

\begin{figure}[htbp]
    \centering
    \includegraphics[width=0.7\textwidth]{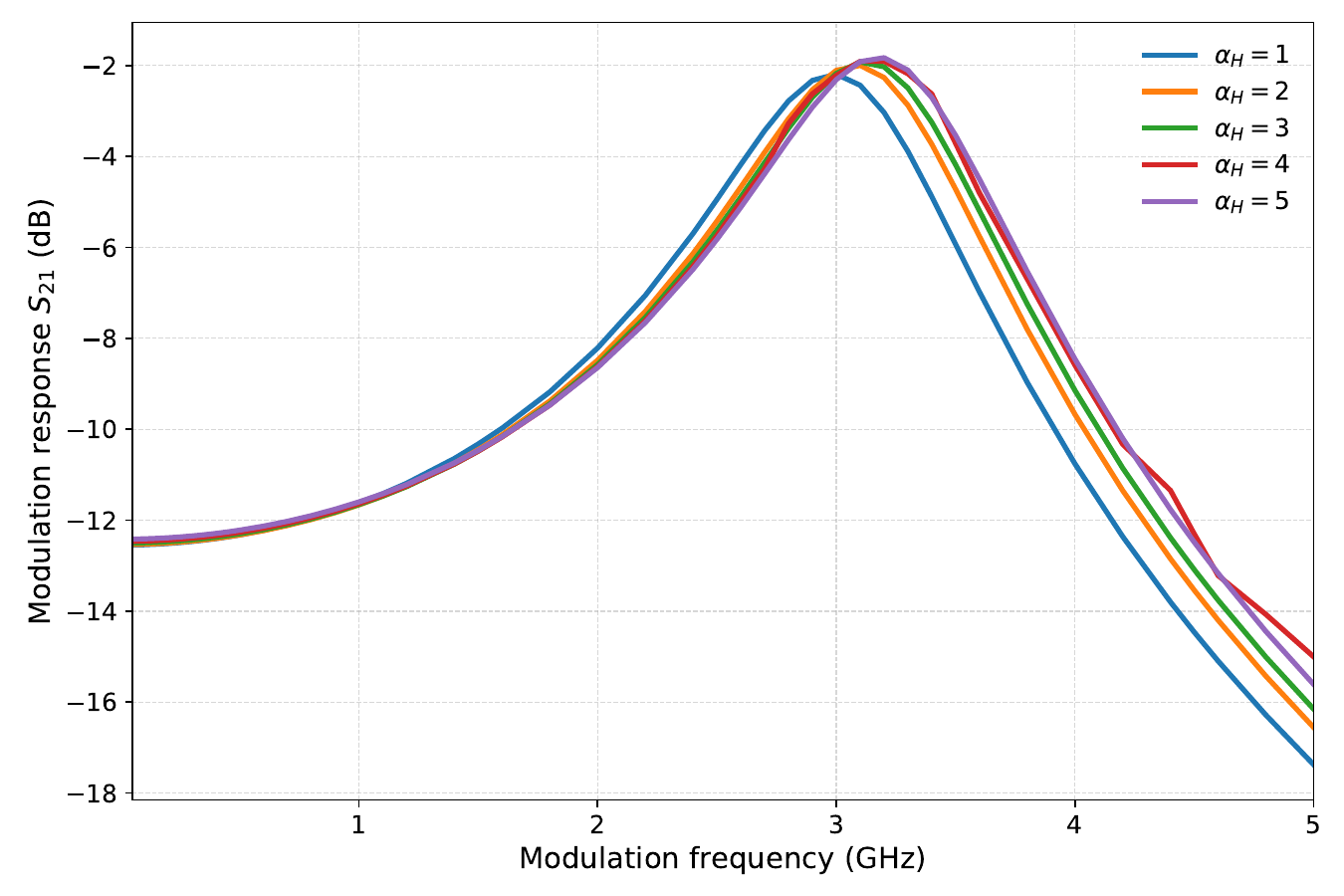}
    \caption{Shape dependence of calculated $S_{12}$ spectra on the strength of gain-index coupling given by Henry's $\alpha$ factor, when the laser frequency lies in the lower wing of the Vernier resonace (-2 GHz detuning). It can be seen that reducing the value of $\alpha$ decreases the relaxation oscillation frequency while the maximum response increases.}
   \label{comparision of different alphas}
\end{figure}

From the comparison we conclude that most of the remaining absolute discrepancies are likely to our choice of model parameters, especially regarding the SOA and also the chip-to-chip coupling efficiency. Specifically the internal SOA parameters, such as the $\alpha$-factor, gain and carrier decay constants, depend critically on the design and fabrication of the internal quantum wells, and are not publicly available. Also the optical chip-to chip coupling loss can only be estimated as it depends on the relative alignment after mutual bonding \cite{Fan2016}. An overall multi-parameter fit might be possible but needs to be left to future work, seen that several of the laser parameters are interrelated with a nonlinear influence. Finally, as described above, the present model is not complete and thus a fully matching fit is not possible, as it overestimates the response at high modulation frequencies.

A first step for improvement could be to identify simplified relations by calculating the influence of only one parameter at a time. For instance, a reason why the model predicts higher frequencies of peak modulation response can have to do with the choice of the linewidth enhancement factor. To investigate this, we have calculated the response for several lower values of $\alpha$, with the results shown in Fig. \ref{comparision of different alphas}. It shows that reducing $\alpha$ shifts the modulation resonance to lower values, and the peak response to higher values, and thus closer to the experimental values. Further refinements of the present model may be possible by including a gain compression coefficient that empirically describes nonlinear effects. Another option is to add a rate for spontaneous emission into the laser mode. 

\section{Summary and conclusions}

Using a hybrid integrated extended-cavity diode laser, we present the first experimental investigation of the modulation response vs fine-tuning the light frequency within the reflectivity peak of its narrowband feedback mirror. The laser comprises an InP-based semiconductor amplifier and a narrowband Vernier feedback mirror formed by a Si$_3$N$_4$ circuit with two micro-ring resonators. Modulation spectra with up to $5~\mathrm{GHz}$ modulation frequency are obtained by adding a weak RF current to the DC diode pump current, while fine-tuning of the laser frequency is achieved via an integrated phase section. To isolate the optical response of the laser from electronic circuit features, the spectra are normalized to the response measured at the Vernier resonance. When tuning into its lower-frequency wing, the low-frequency response is suppressed, while the peak modulation response, due to enhancement by relaxation oscillation, shifts towards higher frequencies and becomes stronger. This behavior is attributed to gain-index coupling combined with detuned loading.

The measurements were compared with numerical results from single-mode rate equations, where gain-index coupling and detuned loading are implemented as the confinement factor and photon lifetime being frequency dependent. When using typical values for the laser parameters, despite its simpleness, the model reproduces the main experimental trends, particularly the progressive reshaping of the spectra and the shift of the modulation peak towards higher frequencies with increasing detuning. 

The results show that the amount of detuning from narrowband Vernier resonance is a central operating parameter that taylors the modulation response without changing the physical laser design. In particular, operation within the lower-frequency wing can be useful for applications requiring a faster response, such as for background-free spectroscopic detection via frequency-modulation (FM)  \cite{FreqModSpect}, or to increase the bandwidth of feedback control for laser frequency stabilization \cite{PoundDreverHall}. While negative detunings appear beneficial for such applications, we note that positive detunings (into the upper wing of the narrowband fedback mirror) should be avoided, since both, experiments \cite{ringresonatorTran} \cite{Albertprivate_2026} and our model, indicate that this region is prone to frequency runaway. The reason is that the detuned loading and gain-index coupling both drive the laser frequency towards higher values. We also note that the investigations presented here are not valid for modulation frequencies higher than the bandwidth of the narrowband feedback, or for exceedingly high pump currents where detuned feedback may promote dual-frequency oscillation \cite{JesseDualFrequency}, self-Q-switching \cite{CuccoSelfQSwitching2026}, or mode-locking \cite{Rimoldi2022, RimoldiSelfPulsing2022, AMemon}.

Future work could include measurements of additional device-specific parameters, such as the RF spectrum of the pump circuit, the carrier lifetime, or the linewidth-enhancement factor. The approach for theoretical description could be refined to obtain better quantitative agreements, such as via the Lang-Kobayashi model \cite{LangKobayashi1980} or fully numerical models \cite{VPIphotonicsPhotonicCircuits} to investigate the influence of additional effects such as from weak side modes, amplified spontaneous emission, multimode oscillation, or nonlinear effects.


\begin{backmatter}

\bmsection{Funding}
A.M., P.J.M.vd S., and K.-J. B. acknowledge funding from the Dutch Research Council (NWO) under the grant ``Ultra-narrowband lasers on a chip'' (No. 16718) and from the European Union's Horizon Europe research and innovation programme under Grant Agreement No. 101135845 (Qu-PIC).

C.R. acknowledges financial support from the European Union's Horizon Europe research and innovation programme under Grant Agreement No. 101070546 (MUQUABIS).

\bmsection{Acknowledgment}
The authors thank A. van Rees (on leave to Chilas B.V.) and C. J. Karels (on leave to the University of Strasbourg) for helpful discussions.

\bmsection{Disclosures}
The authors declare no conflicts of interest.

\bmsection{Data availability}
Data underlying the results presented in this paper are not publicly available at this time but may be obtained from the authors upon reasonable request.

\end{backmatter}

\clearpage

\bibliography{sample}

@article{sensing,
  author  = {Allen, M. G.},
  title   = {Diode laser absorption sensors for gas-dynamic and combustion flows},
  journal = {Meas. Sci. Technol.},
  volume  = {9},
  number  = {4},
  pages   = {545--562},
  year    = {1998},
  doi     = {10.1088/0957-0233/9/4/001}
}

@article{metrology,
  author  = {Jeffries, J. B. and Partridge, D. R. and Hanson, R. K.},
  title   = {Tunable diode laser absorption spectroscopy for combustion diagnostics},
  journal = {Spectrochim. Acta Part B At. Spectrosc.},
  volume  = {122},
  pages   = {20--30},
  year    = {2016},
  doi     = {10.1016/j.sab.2015.01.010}
}

@article{lowlossPIC,
  author  = {Xiang, C. and Jin, W. and Bowers, J. E.},
  title   = {Silicon nitride passive and active photonic integrated circuits: Trends and prospects},
  journal = {Photon. Res.},
  volume  = {10},
  pages   = {A82--A96},
  year    = {2022},
  doi     = {10.1364/PRJ.451391}
}

@article{VernerKomljenovic,
  author  = {Komljenovic, T. and Srinivasan, S. and Norberg, E. and Davenport, M. and Fish, G. and Bowers, J. E.},
  title   = {Widely tunable narrow-linewidth monolithically integrated external-cavity semiconductor lasers},
  journal = {IEEE J. Sel. Top. Quantum Electron.},
  volume  = {21},
  number  = {6},
  pages   = {214--222},
  year    = {2015},
  doi     = {10.1109/JSTQE.2015.2422752}
}

@article{VernierBoller,
  author  = {Boller, K.-J. and van Rees, A. and Fan, Y. and Mak, J. and Lammerink, R. E. M. and Franken, C. A. A. and van der Slot, P. J. M. and Marpaung, D. A. I. and Fallnich, C. and Epping, J. P. and others},
  title   = {Hybrid integrated semiconductor lasers with silicon nitride feedback circuits},
  journal = {Photonics},
  volume  = {7},
  number  = {1},
  pages   = {4},
  year    = {2020},
  doi     = {10.3390/photonics7010004}
}

@inproceedings{HybridBlueKees,
  author    = {Franken, C. A. A. and others},
  title     = {Widely tunable, integrated blue diode laser using the {$\mathrm{Si_3N_4}$} platform},
  booktitle = {CLEO 2024, Technical Digest Series},
  publisher = {Optica Publishing Group},
  year      = {2024},
  pages     = {STh1O.6}
}

@inproceedings{Karels2022,
  author    = {Karels, C. J. and van Rees, A. and van der Slot, P. J. M. and Boller, K.-J.},
  title     = {Intensity modulation of a hybrid integrated diode laser},
  booktitle = {45th Annual Meeting NNV AMO, Egmond aan Zee, Netherlands, Oct. 4-5, 2022},
  publisher = {Nederlandse Natuurkundge Vereniging},
  url       = {https://ris.utwente.nl/ws/portalfiles/portal/286341394/Intensity_modulation_of_a_hybrid_integrated_laser.pdf}
}

@article{keesNature,
  author  = {Franken, C. A. A. and Hendriks, W. A. P. M. and Winkler, L. V. and others},
  title   = {Widely tunable and narrow-linewidth violet lasers enabled by {UV}-transparent materials},
  journal = {Nat. Commun.},
  volume  = {16},
  pages   = {10294},
  year    = {2025},
  doi     = {10.1038/s41467-025-65211-2}
}

@article{Fan2016,
  author  = {Fan, Y. and Epping, J. P. and others},
  title   = {Optically integrated {InP}-{$\mathrm{Si_3N_4}$} hybrid laser},
  journal = {IEEE Photon. J.},
  volume  = {8},
  number  = {6},
  pages   = {1505111},
  year    = {2016},
  doi     = {10.1109/JPHOT.2016.2633402}
}

@article{AlbertModeHop,
  author  = {van Rees, A. and Fan, Y. and Geskus, D. and Klein, E. J. and Oldenbeuving, R. M. and van der Slot, P. J. M. and Boller, K.-J.},
  title   = {Ring resonator enhanced mode-hop-free wavelength tuning of an integrated extended-cavity laser},
  journal = {Opt. Express},
  volume  = {28},
  pages   = {5669--5683},
  year    = {2020}
}

@article{DBR,
  author  = {Akulova, Y. A. and others},
  title   = {Widely tunable electroabsorption-modulated sampled-grating {DBR} laser transmitter},
  journal = {IEEE J. Sel. Top. Quantum Electron.},
  volume  = {8},
  number  = {6},
  pages   = {1349--1357},
  year    = {2002},
  doi     = {10.1109/JSTQE.2002.806677}
}

@article{LWguo,
  author  = {Guo, J. and McLemore, C. A. and Xiang, C. and Lee, D. and Wu, L. and Jin, W. and Kelleher, M. and Jin, N. and Mason, D. and Chang, L. and Feshali, A. and Paniccia, M. and Rakich, P. T. and Vahala, K. J. and Diddams, S. A. and Quinlan, F. and Bowers, J. E.},
  title   = {Chip-based laser with 1-hertz integrated linewidth},
  journal = {Sci. Adv.},
  volume  = {8},
  number  = {43},
  pages   = {eabp9006},
  year    = {2022},
  doi     = {10.1126/sciadv.abp9006}
}

@article{40hzYouwen,
  author  = {Fan, Y. and van Rees, A. and van der Slot, P. J. M. and Mak, J. and Oldenbeuving, R. M. and Hoekman, M. and Geskus, D. and Roeloffzen, C. G. H. and Boller, K.-J.},
  title   = {Hybrid integrated {InP-Si$_3$N$_4$} diode laser with a 40-{Hz} intrinsic linewidth},
  journal = {Opt. Express},
  volume  = {28},
  number  = {15},
  pages   = {21713--21728},
  year    = {2020},
  doi     = {10.1364/OE.398906},
  pmid    = {32752444}
}

@article{OpticalComm2,
  author  = {Oubei, H. M. and Duran, J. R. and Janjua, B. and Wang, H. Y. and Tsai, C. T. and Chi, Y. C. and Ng, T. K. and Kuo, H.-C. and He, J.-H. and Alouini, M. S. and Lin, G.-R. and Ooi, B. S.},
  title   = {4.8 {Gbit/s} 16-{QAM-OFDM} transmission based on compact 450-nm laser for underwater wireless optical communication},
  journal = {Opt. Express},
  volume  = {23},
  number  = {18},
  pages   = {23302--23309},
  year    = {2015},
  doi     = {10.1364/OE.23.023302}
}

@article{AlbertStability,
  author  = {van Rees, A. and others},
  title   = {Long-term absolute frequency stabilization of a hybrid-integrated {InP-Si$_3$N$_4$} diode laser},
  journal = {IEEE Photon. J.},
  volume  = {15},
  number  = {5},
  pages   = {1--8},
  year    = {2023},
  month   = oct,
  note    = {Art. no. 1502408},
  doi     = {10.1109/JPHOT.2023.3320393}
}

@article{SternStability,
  author  = {Stern, L. and Zhang, W. and Chang, L. and Guo, J. and Xiang, C. and Tran, M. A. and Huang, D. and Peters, J. D. and Kinghorn, D. and Bowers, J. E. and Papp, S. B.},
  title   = {Ultra-precise optical-frequency stabilization with heterogeneous {III-V/Si} lasers},
  journal = {Opt. Lett.},
  volume  = {45},
  number  = {18},
  pages   = {5275--5278},
  year    = {2020},
  doi     = {10.1364/OL.398845},
  pmid    = {32932510}
}

@book{riehlefrequencystandard,
  author    = {Riehle, F.},
  title     = {Frequency Standards: Basics and Applications},
  publisher = {Wiley-VCH},
  year      = {2004},
  isbn      = {3-527-40230-6}
}

@article{LWHenry,
  author  = {Henry, C.},
  title   = {Theory of the linewidth of semiconductor lasers},
  journal = {IEEE J. Quantum Electron.},
  volume  = {18},
  number  = {2},
  pages   = {259--264},
  year    = {1982},
  month   = feb,
  doi     = {10.1109/JQE.1982.1071522}
}

@article{ColdrenYariv,
  author  = {Coldren, L. A. and Yariv, A.},
  title   = {Detuned loading in coupled cavity semiconductor lasers---effect on quantum noise and dynamics},
  journal = {Appl. Phys. Lett.},
  volume  = {45},
  number  = {12},
  pages   = {1356--1358},
  year    = {1984},
  doi     = {10.1063/1.95316}
}

@article{ColdrenYariv2,
  author  = {Yariv, A. and Coldren, L. A.},
  title   = {Observation of modulation speed enhancement, frequency modulation suppression, and phase noise reduction by detuned loading},
  journal = {Appl. Phys. Lett.},
  volume  = {46},
  number  = {10},
  pages   = {1015--1017},
  year    = {1985},
  doi     = {10.1063/1.96076}
}

@article{ColdrenTunableLaser,
  author  = {Coldren, L. A.},
  title   = {Monolithic tunable diode lasers},
  journal = {IEEE J. Sel. Top. Quantum Electron.},
  volume  = {6},
  number  = {6},
  pages   = {988--999},
  year    = {2000},
  doi     = {10.1109/2944.902147}
}

@phdthesis{YouwenThesis,
  author  = {Fan, Y.},
  title   = {Hybrid Integrated Diode Lasers Using {InP} and {Si$_3$N$_4$} for Low-Loss, Narrow-Linewidth and Widely Tunable Light Sources},
  school  = {University of Twente},
  address = {Enschede, Netherlands},
  year    = {2020},
  type    = {Ph.D. dissertation},
  url     = {https://ris.utwente.nl/ws/portalfiles/portal/6045166/thesis_Y_Fan.pdf}
}

@article{tworinglaser,
  author  = {Liu, B. and Shakouri, A. and Bowers, J. E.},
  title   = {Wide tunable double ring resonator coupled lasers},
  journal = {IEEE Photon. Technol. Lett.},
  volume  = {14},
  number  = {5},
  pages   = {600--602},
  year    = {2002},
  month   = may,
  doi     = {10.1109/68.998697}
}

@article{roeloffzenlowloss,
  author  = {Roeloffzen, C. G. H. and Hoekman, M. and Klein, E. J. and Wevers, L. S. and Timens, R. B. and Marchenko, D. and Geskus, D. and Dekker, R. and Alippi, A. and Grootjans, R. and van Rees, A. and Oldenbeuving, R. M. and Epping, J. P. and Heideman, R. G. and W{\"o}rhoff, K. and Leinse, A. and Geuzebroek, D. and Schreuder, E. and van Dijk, P. W. L. and Visscher, I. and Taddei, C. and Fan, Y. and Taballione, C. and Liu, Y. and Marpaung, D. and Zhuang, L. and Benelajla, M. and Boller, K.-J.},
  title   = {Low-loss {Si$_3$N$_4$} {TriPleX} optical waveguides: Technology and applications overview},
  journal = {IEEE J. Sel. Top. Quantum Electron.},
  volume  = {24},
  number  = {4},
  pages   = {1--21},
  year    = {2018},
  note    = {Art. no. 4400321},
  doi     = {10.1109/JSTQE.2018.2793945}
}

@article{AMemon,
  author  = {Memon, A. and van Rees, A. and Mak, J. and Fan, Y. and van der Slot, P. J. M. and Bastiaens, H. M. J. and Boller, K.-J.},
  title   = {Absorber-free mode-locking of a hybrid integrated diode laser at sub-{GHz} repetition rate},
  journal = {Photonics},
  volume  = {11},
  number  = {11},
  pages   = {1002},
  year    = {2024},
  doi     = {10.3390/photonics11111002}
}

@article{GuoECDL,
  author  = {Guo, Y. and Li, X. and Jin, M. and Lu, L. and Xie, J. and Chen, J. and Zhou, L.},
  title   = {Hybrid integrated external cavity laser with a 172-nm tuning range},
  journal = {APL Photonics},
  volume  = {7},
  number  = {6},
  pages   = {066101},
  year    = {2022},
  doi     = {10.1063/5.0088119}
}

@article{AgrawalHenry,
  author  = {Agrawal, G. P. and Henry, C. H.},
  title   = {Modulation performance of a semiconductor laser coupled to an external high-{Q} resonator},
  journal = {IEEE J. Quantum Electron.},
  volume  = {24},
  number  = {2},
  pages   = {134--142},
  year    = {1988},
  month   = feb,
  doi     = {10.1109/3.106}
}

@article{VahalaDetunedLoading,
  author  = {Vahala, K. and Yariv, A.},
  title   = {Detuned loading in coupled cavity semiconductor lasers---effect on quantum noise and dynamics},
  journal = {Appl. Phys. Lett.},
  volume  = {45},
  number  = {5},
  pages   = {501--503},
  year    = {1984},
  doi     = {10.1063/1.95316}
}

@inproceedings{frentropnarrowlinewidth800nm,
  author    = {Frentrop, R. and Schilder, N. A. and Hegeman, I. and others},
  title     = {800 nm narrow linewidth tunable hybrid laser based on a dual micro-ring external cavity},
  booktitle = {Novel In-Plane Semiconductor Lasers XXII},
  series    = {Proceedings of SPIE},
  volume    = {12440},
  pages     = {1244003},
  year      = {2023},
  publisher = {SPIE},
  doi       = {10.1117/12.2649902}
}

@article{gardnergas,
  author  = {Gardner, J. W. and Wei, G. and Vincent, T. A. and Volans, K. and Tremlett, P. and Wotherspoon, T. and Dyer, D.},
  title   = {A gas sensor system for harsh environment applications},
  journal = {Procedia Eng.},
  volume  = {120},
  pages   = {275--278},
  year    = {2015},
  doi     = {10.1016/j.proeng.2015.08.608}
}

@inproceedings{opticalclock,
  author    = {Kazakov, G. and Dubey, S. and Fama, F. and Zhou, Z. S. and Beli Silva, C. and Schaffer, S. A. and Bennetts, S. and Schreck, F.},
  title     = {Towards an active optical clock using an optical conveyor within a ring cavity},
  booktitle = {2021 Joint Conference of the European Frequency and Time Forum and IEEE International Frequency Control Symposium (EFTF/IFCS)},
  address   = {Gainesville, FL, USA},
  pages     = {1--5},
  year      = {2021},
  publisher = {IEEE},
  doi       = {10.1109/EFTF/IFCS52194.2021.9604232}
}

@article{taballioneQuantum,
  author  = {Taballione, C. and Wolterink, T. A. W. and Lugani, J. and Eckstein, A. and Bell, B. A. and Grootjans, R. and Visscher, I. and Geskus, D. and Roeloffzen, C. G. H. and Renema, J. J. and Walmsley, I. A. and Pinkse, P. W. H. and Boller, K.-J.},
  title   = {{8$\times$8} reconfigurable quantum photonic processor based on silicon nitride waveguides},
  journal = {Opt. Express},
  volume  = {27},
  number  = {19},
  pages   = {26842--26857},
  year    = {2019},
  doi     = {10.1364/OE.27.026842}
}

@article{mahmudlu,
  author  = {Mahmudlu, H. and Johanning, R. and Khodadad Kashi, A. and van Rees, A. and Epping, J. P. and Haldar, R. and Boller, K.-J. and Kues, M.},
  title   = {Fully on-chip photonic turnkey quantum source for entangled qubit/qudit state generation},
  journal = {Nat. Photon.},
  volume  = {17},
  pages   = {518--524},
  year    = {2023},
  doi     = {10.1038/s41566-023-01193-1}
}

@article{hertzlinewidth,
  author  = {Jin, W. and Yang, Q.-F. and Chang, L. and Shen, B. and Wang, H. and Leal, M. A. and Wu, L. and Gao, M. and Feshali, A. and Paniccia, M. and Vahala, K. J. and Bowers, J. E.},
  title   = {Hertz-linewidth semiconductor lasers using {CMOS}-ready ultra-high-{Q} microresonators},
  journal = {Nat. Photon.},
  volume  = {15},
  pages   = {346--353},
  year    = {2021},
  doi     = {10.1038/s41566-021-00761-7}
}

@article{ringresonatorTran,
  author  = {Tran, M. A. and Huang, D. and Guo, J. and Komljenovic, T. and Morton, P. A. and Bowers, J. E.},
  title   = {Ring-resonator based widely-tunable narrow-linewidth {Si/InP} integrated lasers},
  journal = {IEEE J. Sel. Top. Quantum Electron.},
  volume  = {26},
  number  = {2},
  pages   = {1--14},
  year    = {2020},
  note    = {Art. no. 1500514},
  doi     = {10.1109/JSTQE.2019.2935274}
}

@misc{Albertprivate_2026,
  author = {van Rees, A.},
  title  = {Private communication},
  year   = {2026},
  note   = {}
}

@inproceedings{MatsumotoTunableLaser,
  author    = {Matsumoto, T. and Suzuki, A. and Takahashi, M. and Watanabe, S. and Ishii, S. and Suzuki, K. and Kaneko, T. and Yamazaki, H. and Sakuma, N.},
  title     = {Narrow spectral linewidth full band tunable laser based on waveguide ring resonators with low power consumption},
  booktitle = {Optical Fiber Communication Conference/National Fiber Optic Engineers Conference 2010},
  pages     = {OThQ5},
  year      = {2010},
  publisher = {Optica Publishing Group}
}

@article{NemotoTunableRing,
  author  = {Nemoto, K. and Kita, T. and Yamada, H.},
  title   = {Narrow-spectral-linewidth wavelength-tunable laser diode with {Si} wire waveguide ring resonators},
  journal = {Appl. Phys. Express},
  volume  = {5},
  number  = {8},
  pages   = {082701},
  year    = {2012},
  doi     = {10.1143/APEX.5.082701}
}

@article{VahalaRelaxationResonance,
  author  = {Vahala, K. and Harder, C. and Yariv, A.},
  title   = {Observation of relaxation resonance effects in the field spectrum of semiconductor lasers},
  journal = {Appl. Phys. Lett.},
  volume  = {42},
  number  = {3},
  pages   = {211--213},
  year    = {1983},
  doi     = {10.1063/1.93894}
}

@book{ColdrenBook,
  author    = {Coldren, L. A. and Corzine, S. W. and Ma{\v{s}}anovi{\'c}, M. L.},
  title     = {Diode Lasers and Photonic Integrated Circuits},
  edition   = {2},
  publisher = {John Wiley \& Sons},
  year      = {2012},
  doi       = {10.1002/9781118148167}
}

@misc{VPIphotonicsPhotonicCircuits,
  author       = {{VPIphotonics}},
  title        = {{VPIcomponentMaker Photonic Circuits}},
  howpublished = {VPIphotonics product documentation},
  year         = {2026},
  note         = {Accessed: 2026-08-29},
  url          = {https://www.vpiphotonics.com/Tools/PhotonicCircuits/}
}

@article{LangKobayashi1980,
  author  = {Lang, R. and Kobayashi, K.},
  title   = {External optical feedback effects on semiconductor injection laser properties},
  journal = {IEEE J. Quantum Electron.},
  volume  = {16},
  number  = {3},
  pages   = {347--355},
  year    = {1980},
  doi     = {10.1109/JQE.1980.1070479}
}

@article{JesseDualFrequency,
  author  = {Mak, J. and van Rees, A. and Lammerink, R. E. M. and Geskus, D. and Fan, Y. and van der Slot, P. J. M. and Roeloffzen, C. G. H. and Boller, K.-J.},
  title   = {High spectral purity microwave generation using a dual-frequency hybrid integrated semiconductor-dielectric waveguide laser},
  journal = {OSA Continuum},
  volume  = {4},
  number  = {8},
  pages   = {2133--2142},
  year    = {2021},
  doi     = {10.1364/OSAC.424586}
}

@article{CuccoSelfQSwitching2026,
  author       = {Cucco, S. and Memon, A. and Novarese, M. and Columbo, L. L. and Boller, K.-J. and Rimoldi, C. and Gioannini, M.},
  title        = {Dispersive self-{Q} switching in a {III-V/SiN} laser with a very narrow band mirror: Matching theory with experiments},
  journal      = {Opt. Lett.},
  volume       = {51},
  number       = {20},
  pages        = {5749--5752},
  year         = {2026},
  doi          = {10.1364/OL.612793},
}

@article{PoundDreverHall,
  author  = {Ji, W. and Hu, Y. and Wei, Q. and Zhu, X. and Kong, D. and Cui, X. and Xu, P. and Dai, H. and Liao, S. and Chen, Y. and Jiang, X.},
  title   = {Modeling, analysis, and loop optimization of the Pound--Drever--Hall loop for ultra-stable lasers},
  journal = {Appl. Opt.},
  volume  = {65},
  number  = {3},
  pages   = {729--737},
  year    = {2026},
  doi     = {10.1364/AO.560445}
}

@article{FreqModSpect,
  author  = {Li, C. and Shao, L. and Meng, H. and Wei, J. and Qiu, X. and He, Q. and Ma, W. and Deng, L. and Chen, Y.},
  title   = {High-speed multi-pass tunable diode laser absorption spectrometer based on frequency-modulation spectroscopy},
  journal = {Opt. Express},
  volume  = {26},
  number  = {22},
  pages   = {29330--29339},
  year    = {2018},
  doi     = {10.1364/OE.26.029330}
}

@article{Rimoldi2022,
  author  = {Rimoldi, C. and Columbo, L. L. and Bovington, J. and Romero-Garc{\'i}a, S. and Gioannini, M.},
  title   = {Damping of relaxation oscillations, photon-photon resonance, and tolerance to external optical feedback of {III-V/SiN} hybrid lasers with a dispersive narrow band mirror},
  journal = {Opt. Express},
  volume  = {30},
  number  = {7},
  pages   = {11090--11109},
  year    = {2022},
  doi     = {10.1364/OE.452155}
}

@article{Fleming1981,
  author  = {Fleming, M. W. and Mooradian, A.},
  title   = {Spectral characteristics of external-cavity controlled semiconductor lasers},
  journal = {IEEE J. Quantum Electron.},
  volume  = {QE-17},
  number  = {1},
  pages   = {44--59},
  year    = {1981},
  doi     = {10.1109/JQE.1981.1070634}
}

@article{RimoldiSelfPulsing2022,
  author  = {Rimoldi, C. and Columbo, L. L. and Bovington, J. and Romero-Garc{\'i}a, S. and Gioannini, M.},
  title   = {{CW} emission and self-pulsing in a {III-V/SiN} hybrid laser with narrow band mirror},
  journal = {IEEE Photon. J.},
  volume  = {14},
  number  = {4},
  pages   = {1--7},
  year    = {2022},
  note    = {Art. no. 1540707},
  doi     = {10.1109/JPHOT.2022.3188202}
}

\end{document}